\documentclass[aps,prl,nofootinbib,twocolumn,nobibnotes,superscriptaddress,floatfix,notitlepage]{revtex4-2}
\usepackage{graphicx}
\usepackage{amsmath,amsfonts,amssymb}
\usepackage{color}
\usepackage{verbatim}
\usepackage{enumitem}
\usepackage{aas_macros}
\usepackage[breaklinks,colorlinks,urlcolor=magenta,citecolor=blue,linkcolor=blue]{hyperref}

\newcommand{\td}{{\rm d}}

\newcommand{\be}{\begin{equation}}
\newcommand{\ee}{\end{equation}}
\newcommand{\bea}{\begin{equation} \begin{aligned}}
\newcommand{\eea}{\end{aligned} \end{equation}}

\def\lsim{\mathrel{\raise.3ex\hbox{$<$\kern-.75em\lower1ex\hbox{$\sim$}}}}
\def\gsim{\mathrel{\raise.3ex\hbox{$>$\kern-.75em\lower1ex\hbox{$\sim$}}}}

\newcommand{\papertitle}{Excluding not-quite-primordial black holes as seeds of Little Red Dots}
\begin{document}

\title{\papertitle}

\author{Antonio~J.~Iovino}
\email{a.iovino@nyu.edu}
\affiliation{Center for Astrophysics and Space Science (CASS), New York University Abu Dhabi, PO Box 129188, Abu Dhabi, UAE}
\author{Gabriele~Perna}
\email{gabriele.perna@kbfi.ee}
\affiliation{Laboratory of High Energy and Computational Physics, NICPB, Rävala 10, Tallinn, 10143, Estonia}
\author{Juan~Urrutia}
\email{juan.urrutia@kbfi.ee}

\thanks{\\All authors contributed equally to the manuscript.}
\affiliation{Instituto de Física Teórica UAM/CSIC, C/ Nicolás Cabrera 13--15, Universidad Autónoma de Madrid, Cantoblanco, 28049 Madrid, Spain}
\affiliation{Laboratory of High Energy and Computational Physics, NICPB, Rävala 10, Tallinn, 10143, Estonia}

\begin{abstract}
It has recently been proposed that the Little Red Dots (LRDs) seen by JWST could originate from not-quite-primordial black holes (NQPBHs) formed at $z\gtrsim200$ in the halos of an enhanced small-scale curvature spectrum. Going beyond some simplifying assumptions of the original proposal, we show that placing a black hole in most LRD hosts requires an enhancement that exceeds the bounds from early reionisation and ultrafaint-dwarf heating. Only a very narrow log-normal peak is close to the bounds, while the broader broken power laws typical of enhanced spectra are firmly excluded.
\end{abstract}

\maketitle
\noindent\textbf{Introduction  -- }Astrophysical black holes (BHs) span many orders of magnitude in mass, from the stellar-mass holes detected by the LIGO-Virgo-KAGRA collaboration~\cite{LIGOScientific:2016aoc,LIGOScientific:2018mvr,LIGOScientific:2020ibl,KAGRA:2021vkt,LIGOScientific:2025slb,LIGOScientific:2026wfs}, expected to be the end products of stellar evolution~\cite{Belczynski:2016obo,Mandel:2018hfr}, to the supermassive black holes (SMBHs) at the centre of almost every galaxy~\cite{Magorrian:1997hw,Ferrarese:2000se,Gebhardt:2000fk,GRAVITY:2018ofz,EventHorizonTelescope:2019dse,EventHorizonTelescope:2022wkp}, whose origin is far less certain~\cite{Rees:1984si,Volonteri:2010wz,Latif:2016qau,Woods:2018lty,Inayoshi:2019fun,Volonteri:2021sfo,Regan:2024wsu}. Among the proposed seeds, direct-collapse black holes (DCBHs)~\cite{Loeb:1994wv,Bromm:2002hb,Begelman:2006db,Lodato:2006hw,Spaans:2006ur,Regan:2008rv,Begelman:2009ty,Hosokawa:2012uq,Hosokawa:2013mba,Woods:2017bhg,Haemmerle:2019ugt,Shibata:2002br,Umeda:2016smj} form when the gas of an atomic-cooling halo is kept from fragmenting\footnote{How fine-tuned these conditions are has been discussed in Refs.~\cite{Dijkstra:2008jk,Agarwal:2012qm,Habouzit:2016nyf,Chon:2016nmh}; this setup has also been proposed to lie behind the Little Red Dots~\cite{Zwick:2025eik,Begelman:2025upi,Nandal:2026chi}.} and collapses into a supermassive star, which leaves a seed of $10^4$--$10^6\,M_\odot$. In Ref.~\cite{Qin:2025ymc} it was pointed out that these conditions are met naturally at $1+z\gtrsim200$, where the cosmic microwave background (CMB) itself plays the role of the Lyman--Werner source and no star has yet polluted the gas. These are called not-quite-primordial black holes (NQPBHs)~\cite{Qin:2025ymc,Cyr:2025tkt}. They form between $1+z\simeq200$, below which the CMB no longer suppresses H$_2$, and $1+z\simeq280$, above which the Jeans mass of the gas, kept at the CMB temperature by Compton scattering, exceeds the atomic-cooling mass, in halos of a few $10^5\,M_\odot$. The standard primordial spectrum~\cite{Press:1973iz,Sheth:1999mn} makes too few such halos, and an enhancement of the small-scale power~\cite{Hutsi:2022fzw,Parashari:2023cui,Hirano:2023auh,Gouttenoire:2023nzr} is required.

Such seeds have been proposed as a natural origin for the Little Red Dots (LRDs) that JWST has found at $z\simeq5$~\cite{Qin:2025ymc,2023Natur.616..266L,Matthee:2023utn,Greene:2024phl,Kocevski:2025tft,Kumar:2026vev}. Refs.~\cite{Qin:2025ymc,Kumar:2026vev} reach this conclusion by matching the number density of the seeds to that of the LRDs. With respect to Ref.~\cite{Qin:2025ymc}, our analysis differs in the following points.
\begin{itemize}
    \item \emph{Number of seeds.} Following the model of Ref.~\cite{Urrutia:2026ejd}, a LRD forms when a massive halo that already hosts a black hole undergoes a major merger, requiring most of the massive halos $\mathcal{O}\left(10^{10}\,M_{\odot}\right)$ to host one. Since NQPBHs form only once and then spread throughout the matter, seeds must be far more numerous than LRDs at low-$z$.
    \item \emph{Physics of the seeding.} The gas needs at least a free-fall time to collapse, so that only the halos that virialise by $z\simeq223$ form a seed before H$_2$ cooling sets in. The mass of the seed and the fraction of halos that form one depend on the mass and on the spin of the halo~\cite{Lodato:2006hw}. We adopt the Sheth--Tormen mass function with a top-hat filter, the standard description for cold dark matter, while the original proposal relies on the Press--Schechter one with a sharp-$k$ filter.
    \item \emph{Power spectrum and bounds.} Contrary to previous analyses, we impose the bounds on early reionisation~\cite{Qin:2025ymc} at every redshift, since the presence of a peak produces most atomic-cooling halos much earlier than $z=19$. In addition, we evaluate the heating of the stars of ultrafaint dwarfs (UFDs)~\cite{Graham:2024hah} for the actual finite-size spectra we consider and adopting the same mass function used for the seeds. 
\end{itemize}

Taking all of these considerations, we show in this \emph{Letter} that the requirement for NQPBHs to be the seeds of the LRDs are far more demanding and thus cannot be met in realistic conditions. The paper is organized as follows, we start with the description of the halo mass function, then we describe how this translates into the NQPBH mass function. Later we discuss the relevant bounds at the scales relevant for NQPBHs formation and the necessary conditions for producing enough LRDs. Finally we describe the robusteness of our results to the physical uncertainties and we conclude.

\noindent\textbf{Halo formation  -- } In $\Lambda$CDM the halos in which NQPBHs can form are far too rare. To boost their abundance, we enhance the primordial curvature spectrum with a log-normal peak,
\be\label{eq:curvature}
\mathcal{P}_\zeta(k)=A_s\left(\frac{k}{k_*}\right)^{n_s-1}+\frac{A}{\sqrt{2\pi\delta^2}}\exp\left[-\frac{\ln^2(k/k_p)}{2\delta^2}\right]\,,
\ee
where $A_s=2.097\times10^{-9}$, $n_s=0.9649$~\cite{Planck:2018vyg} and $k_*=0.05\,{\rm Mpc}^{-1}$, so that $A$ is the power integrated over $\ln k$. We fix $\delta=0.1$ and return to wider peaks and to other shapes below. The linear matter spectrum is
\be\label{eq:delta2}
\Delta^2(k,z)=\frac{4}{25}\left(\frac{k}{H_0}\right)^4\frac{T^2(k)\,D^2(z)}{\Omega_m^2}\,\mathcal{P}_\zeta(k)\,,
\ee
with $T$ the transfer function of Ref.~\cite{Eisenstein:1997ik} for the Planck cosmology~\cite{Planck:2018vyg} and $D(z)$ the growth factor, normalised to the scale factor in the matter era, we discuss the validity of scale-independent linear growth in Appendix~\ref{app:linear}. The abundance of the halos follows from the variance of the linear density field smoothed on the scale of the halo,
\be\label{eq:variance}
S(M)\equiv\sigma^2(M)=\int\td\ln k\,\Delta^2(k)\,W^2\!\left(k\,r(M)\right)\,,
\ee
\be\label{eq:hmf}
\frac{\td n_h}{\td\ln M}=\bar\rho_M\left|\frac{\td S}{\td M}\right|f(\delta_c,S)\,,
\ee
where $r(M)$ is the radius that encloses the mass $M$ at the mean density $\bar\rho_M$, $\delta_c=1.686$, $W$ is the filter and $f$ the multiplicity function. 

We take the Sheth--Tormen (ST) multiplicity function~\cite{Sheth:1999mn,Sheth:1999su,Sheth:2001dp} and a top-hat filter in real space, $W(x)=3(\sin x-x\cos x)/x^3$, the description that has been tested against $N$-body simulations of cold dark matter up to $z\simeq30$, where it still describes the abundance of the rarest halos~\cite{Reed:2006rw,Lukic:2007fc}. The original proposal used the Press--Schechter (PS) multiplicity function~\cite{Press:1973iz,Bond:1990iw} with a sharp-$k$ filter, and neither choice is adequate here. The seeding halos are rare, $\nu\equiv\delta_c/\sqrt S\simeq4-4.5$, so their abundance depends strongly on the multiplicity function chosen, i.e. for the same variance, PS predicts 4 to 8 times fewer than ST. For a narrow peak, moreover, the two filters give different results, as we discuss below. For these reasons we adopt the sharp-$k$ setup of Ref.~\cite{Qin:2025ymc} only for comparison, (for more details see Appendix~\ref{app:ps}).

\begin{figure}[t!]
\centering
\includegraphics[width=\columnwidth]{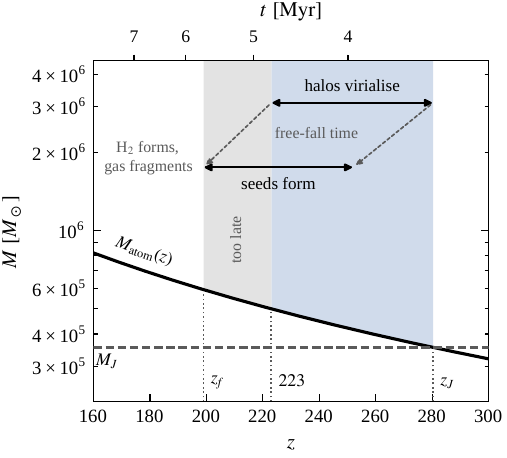}
\caption{Where and when NQPBHs form. Halos above the atomic-cooling mass $M_{\rm atom}(z)$, Eq.~\eqref{eq:BL} (solid), and the Jeans mass $M_J$ (dashed) virialise between $z_J$ and $z_f$; only those that do so by $z=223$ (blue) form a seed before $z_f$, a free-fall time later (arrows).}
\label{fig:window}
\end{figure}

\noindent\textbf{Seed formation  -- }The process of formation of NQPBHs is driven by the same chemistry as direct collapse. At $1+z\gtrsim200$ the CMB destroys H$^-$, through which H$_2$ mainly forms~\cite{Galli:1998dh,Abel:1996kh,Hirata:2006bt}, as a stellar Lyman--Werner background does in the standard DCBH channel~\cite{Omukai:2000ic,Shang:2009ij,Sugimura:2014sqa,Wolcott-Green:2016grm}, and the gas of a halo above the atomic-cooling mass~\cite{Barkana:2000fd}
\be\label{eq:BL}
M_{\rm atom}(z)\simeq5.3\times10^7\,M_\odot\left(\frac{1+z}{10}\right)^{-3/2}
\ee
stays at $\sim10^4\,$K and contracts isothermally into a single supermassive star~\cite{Inayoshi:2019fun,Bromm:2002hb,Begelman:2006db,Hosokawa:2013mba}. Three conditions delimit when this can happen (Fig.~\ref{fig:window}):
\begin{itemize}
    \item the halo must hold its gas, kept at $T_{\rm CMB}$ by Compton scattering~\cite{Seager:1999km,Naoz:2006ye},
    \item its mass must exceed the Jeans mass $M_J=3.6\times10^5\,M_\odot$, which is larger than $M_{\rm atom}$ above $z_J=280$,
    \item and H$_2$ must stay suppressed until the seed has formed, which holds down to $z_f=199$~\cite{Qin:2025ymc}. 
\end{itemize}
On top of these conditions, the gas needs at least a free-fall time to collapse, so that the third one also requires the halo to virialise early enough. In matter domination, the free-fall time is a fixed fraction of the age of the Universe, $t_{\rm ff}=t/(4\sqrt2)$, so that a halo that virialises at $z_v$ forms its seed at $1+z_s\simeq0.9\,(1+z_v)$. Halos virialise throughout $z_f<z<z_J$, but only those that have done so by $z\simeq223$ form a seed before $z_f$. Since a free-fall time is the least that the collapse can take, we count the seeds in the halos that are above $M_{\rm atom}$ at $z=223$, and we keep as a limiting case the prompt collapse assumed so far, in which every halo above $M_{\rm atom}$ at $z_f$ is seeded. We assume throughout, as Ref.~\cite{Qin:2025ymc}, that the collapse is isothermal, although H$_2$ can also form through H$_2^+$, which the CMB does not destroy in its lowest levels (Appendix~\ref{app:h2}).

A further effect to be considered is that not every halo makes a seed. Following Ref.~\cite{Lodato:2006hw}, in fact, the gas settles into a disc that holds a fraction $m_d$ of the mass of the halo, and the part of it that reaches the centre is set by the spin $\lambda$,
\be\label{eq:spin_mass}
m_{\rm BH}(M,\lambda)=m_d\,M\left[1-\sqrt{\lambda/\lambda_{\rm max}(M,z)}\,\right]_+\,,
\ee
\be\label{eq:lambda_max}
\lambda_{\rm max}(M,z)=\frac{m_d\,Q_c}{8}\,\frac{m_d}{j_d}\sqrt{\frac{T_{\rm vir}(M,z)}{T_{\rm gas}}}\,,
\ee
with $m_d=j_d=0.05$, $Q_c=2$ the Toomre parameter at which the disc becomes unstable~\cite{Toomre:1964zx} and $T_{\rm gas}=4\times10^3\,$K. The spins are log-normal distributed, with median $\lambda_0=0.04$ and dispersion $\sigma_\lambda=0.55$~\cite{Bett:2006zy,Davis:2008nn}, and the halos with $\lambda\geq\lambda_{\rm max}$ make no seed, so that a fraction $f_s(M)=P[\lambda<\lambda_{\rm max}(M)]$ of the halos of mass $M$ is occupied, about a tenth at the threshold and more above it. The number density of the seeds is then
\be\label{eq:nseed}
n_{\rm seed}=\int\td\ln M\,f_s(M)\,\frac{\td n_h}{\td\ln M}\,,
\ee
over the halos above $M_{\rm atom}$ at $z=223$; their typical mass is $4\times10^{3}\,M_\odot$ (Appendix~\ref{app:seeding}).

\noindent\textbf{Bounds on the enhancement -- } Two main bounds confine the enhancement. Both are set by halos close in scale to the seeding ones, and neither depends on how the gas collapses.

\emph{Early reionisation.} Once H$_2$ is no longer suppressed, the atomic-cooling halos form stars, seeded or not, while the minihalos are sterilised by their Lyman--Werner radiation~\cite{Barkana:2000fd}. The ionising photons of these stars must not reionise the Universe too early. The relevant quantity is the fraction of matter collapsed in atomic-cooling halos,
\be\label{eq:fcoll}
f_{\rm coll}(z)=\int_{\ln M_{\rm atom}(z)}\td\ln M\,\frac{M}{\bar\rho_M}\,\frac{\td n_h}{\td\ln M}\,,
\ee
and Ref.~\cite{Qin:2025ymc} requires $\zeta f_{\rm coll}<1$ at $z=19$, where $\zeta=10$ is the number of ionising photons per collapsed baryon. For a smooth spectrum $f_{\rm coll}$ grows with time and imposing the bound directly at late-times is sufficient. However, a peak makes atomic-cooling halos much earlier. We therefore impose
\be\label{eq:early}
f_{\rm coll}(z)<\zeta^{-1}=0.1\quad{\rm for}\quad19\le z\le z_f\,.
\ee
Notice that Eq.~\eqref{eq:early} is only a proxy, since it neglects recombinations, which at these redshifts are much faster than the expansion. For this reason we also follow the ionised fraction $Q$~\cite{Shapiro:1987zz,Madau:1998cd,Barkana:2000fd},
\be\label{eq:Q}
\frac{\td Q}{\td t}=\zeta\,\frac{\td f_{\rm coll}}{\td t}-C\,\alpha_B\,\bar n_e\,Q\,,
\ee
where $\bar n_e$ is the mean electron density of the ionised gas, $\alpha_B$ its recombination coefficient, evaluated at the temperature at which photoheating balances Compton cooling, and $C$ its clumping factor. We then compute the optical depth accumulated before $z=15$,
\be\label{eq:tau}
\Delta\tau=c\,\sigma_T\int_{z>15}\td t\,\bar n_e\,Q\,,
\ee
and we require it to be smaller than the limit that the CMB sets on the contribution of high redshifts, $\Delta\tau<0.02$~\cite{Heinrich:2021ufa}.

\begin{figure*}[t!]
\centering
\includegraphics[width=\textwidth]{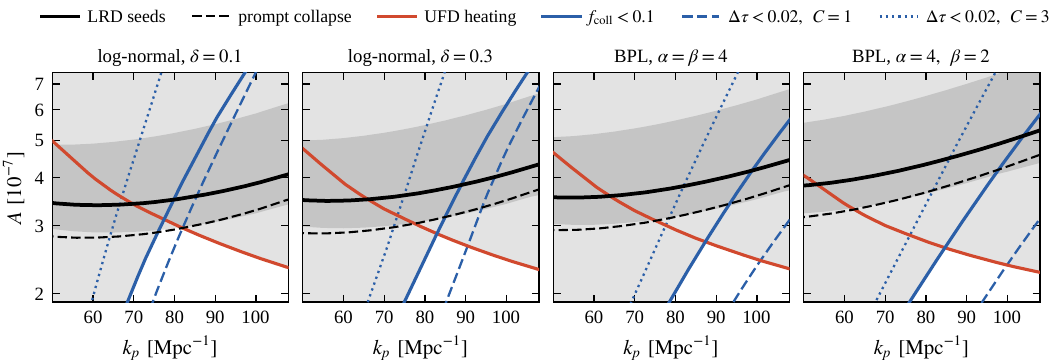}
\caption{Required enhancement $A$ of the power spectrum for being the LRDs seeds, Eq.~\eqref{eq:lrd_share}, as function of the peak position $k_p$. Black: halos virialised by $z=223$ (solid, with the spread of the seeding parameters) and prompt collapse (dashed). Blue: early reionisation, Eq.~\eqref{eq:early} (solid), and optical depth, Eq.~\eqref{eq:tau}, for $\zeta=10$ and two clumping factors (dashed, dotted). Red: heating of UFDs. The grey region is excluded by Eq.~\eqref{eq:early} and by heating.}
\label{fig:shapes}
\end{figure*}

We show the resulting bound in Fig.~\ref{fig:shapes} and we list some subtleties in the following. First, in good approximation at early times, $\Delta\tau$ depends approximately on the ratio $\zeta/C$, and the clumping factor is not known at these redshifts. For $\zeta=10$ and $C=1$ the bound is stronger than Eq.~\eqref{eq:early} for every shape and it weakens as $C$ grows. For $C=3$ a narrow peak is allowed in a small range of $k_p$, while the wider shapes remain excluded. Lowering $\zeta$ by a factor of two in Eq.~\eqref{eq:early} has the same effect. Second, the bound depends on the star-formation history. In Eq.~\eqref{eq:Q} each baryon contributes only once, when it first collapses into an atomic-cooling halo. If the stars form instead at the rate at which the halos grow, the bound becomes stronger and all the shapes remain excluded up to $C\simeq5$. Third, the limit of Ref.~\cite{Heinrich:2021ufa} refers to $15<z<30$, while for a narrow peak most of the optical depth is accumulated earlier. For these reasons we take Eq.~\eqref{eq:early} as our reference in the following, and we regard the dashed and dotted lines of Fig.~\ref{fig:shapes} as an estimate of its uncertainty.

\emph{Heating of ultrafaint dwarfs.} The halos that the enhancement produces at these redshifts are much denser than those of $\Lambda$CDM and can survive until today as clumps inside larger halos. Their gravitational encounters with the stars of an ultrafaint dwarf galaxy heat the stellar system, and the observed half-light radius of Segue~I then limits the fraction $f_{\rm lim}$ of the dark matter that clumps of given mass and density can constitute~\cite{Graham:2023unf,Graham:2024hah}. Following Ref.~\cite{Graham:2024hah}, a halo of mass $M$ that has collapsed by redshift $z$ is described as a Navarro--Frenk--White clump with characteristic density $\rho_s(z)\propto\Delta\,\bar\rho_M\,(1+z)^3$ and $\Delta=200$, and the bound reads
\be\label{eq:heating}
\frac{M}{\bar\rho_M}\,\frac{\td n_h}{\td\ln M}(M,z)<f_{\rm lim}\big(M,\rho_s(z)\big)
\ee
for every $M$ and $z$. Taking into account the shape dependence of the power spectrum into Eq.~\eqref{eq:heating}, we find that the bound is set by clumps of $\sim10^5\,M_\odot$ formed at $z\simeq200$, i.e. by halos close in mass and in formation time to those that host the seeds.

We stress that, contrary to early reionisation, this bound is purely gravitational and does not depend on the star-formation history. Its main uncertainty is the density of the clumps. For the denser clumps expected from a collapse this early, $\Delta=1390$ in Ref.~\cite{Graham:2024hah}, the bound becomes three times stronger, so that $\Delta=200$ is a conservative choice.

\noindent\textbf{LRD conditions -- } The LRDs are compact and red sources with broad emission lines, whose comoving number density at $z=5.5$ is $n_{\rm LRD}=2.9\times10^{-5}\,{\rm Mpc}^{-3}$~\cite{Kocevski:2025tft}. We follow the model of Ref.~\cite{Urrutia:2026ejd}, which fits their abundance, sizes and luminosity functions. In this model an LRD is a black hole that accretes above the Eddington rate after a major merger in a halo of $10^{10.4}$--$10^{11}\,M_\odot$, consistently with their clustering~\cite{Zhang:2026beu}. From the posterior of the model we find that at least two thirds of the halos above $M_{\rm LRD}=10^{10.5}\,M_\odot$ at $z=5.5$ must already host a black hole. Notice that this condition depends on the model only through two observables, namely the clustering, which fixes the mass of the hosts, and the number density, which fixes the duty cycle, while the only model-dependent assumption is that LRDs host a black hole. The masses of the NQPBHs and the fraction of halos that host one are consistent with the seeds required by the model (Appendix~\ref{app:lrd}). The problem is instead their number, since NQPBHs all form before $z_f$ and are then distributed among the halos in proportion to their mass, so that many of them are needed in order to place at least one in most of the LRD hosts.

More precisely, a halo of mass $M$ contains on average $N(M)=n_{\rm seed}M/(F\bar\rho_M)$ seeded progenitors, where $F\simeq0.7$ is the fraction of the mass that at $z=5.5$ is in halos above the seeding threshold, and the condition reads
\be\label{eq:lrd_share}
P_{\rm LRD}=\frac{\displaystyle\int_{\ln M_{\rm LRD}}\td\ln M\,\frac{\td n_h}{\td\ln M}\left[1-e^{-N(M)}\right]}{\displaystyle\int_{\ln M_{\rm LRD}}\td\ln M\,\frac{\td n_h}{\td\ln M}}\geq0.67\,.
\ee
We find that Eq.~\eqref{eq:lrd_share} requires $n_{\rm seed}\simeq0.5\,{\rm Mpc}^{-3}$, i.e. four orders of magnitude more seeds than LRDs. Refs.~\cite{Qin:2025ymc,Kumar:2026vev} match instead the number density of the black holes to that of the LRDs. Consequently, the fiducial spectrum of Ref.~\cite{Qin:2025ymc}, in which a peak at $k=100\,{\rm Mpc}^{-1}$ enhances the power by a factor of 310, corresponds to $A=1.2\times10^{-7}$ in Eq.~\eqref{eq:curvature}, while Eq.~\eqref{eq:lrd_share} requires an amplitude three times larger at the same $k_p$.

Solving Eq.~\eqref{eq:lrd_share} for the amplitude, we obtain the black lines of Fig.~\ref{fig:shapes}. For prompt collapse and a narrow peak, the required amplitude lies slightly below the bounds around $k_p\simeq80\,{\rm Mpc}^{-1}$, leaving a small region in which NQPBHs alone could seed the LRDs. This region disappears once the collapse time is taken into account. Indeed, the halos that have virialised by $z=223$ are fewer than those at $z_f$ and, since they are rare, recovering the same number of seeds requires a larger amplitude, which is excluded for every $k_p$.

\noindent\textbf{Robustness -- } Changing the shape of the power spectrum does not change our results. The early-reionisation bound is set by halos heavier than the seeding ones, which respond to the low-$k$ side of the enhancement, that thus tightens as the peak widens (Fig.~\ref{fig:shapes}). A narrow feature, moreover, is not what the simplest models produce. In single-field inflation the spectrum cannot grow much faster than $k^4$~\cite{Byrnes:2018txb}, and the enhancement generated by a phase of ultra-slow roll is better described by a broken power law (BPL)~\cite{Franciolini:2023pbf},
\be\label{eq:bpl}
\mathcal{P}_\zeta(k)=A_s\left(\frac{k}{k_*}\right)^{n_s-1}+A_p\,\frac{\alpha+\beta}{\beta\,(k/k_p)^{-\alpha}+\alpha\,(k/k_p)^{\beta}}\,,
\ee
which rises as $k^\alpha$ and falls as $k^{-\beta}$. Its $k^\alpha$ wing reaches the atomic-cooling halos, and the required amplitude lies well above the bounds already in the most favourable case, $\alpha=\beta=4$, where it remains excluded also when recombinations are included with $C=3$. The same holds for the spectrum from the non-adiabatic production of a heavy field proposed for NQPBHs in Ref.~\cite{Kumar:2026vev}, which rises as $k^3$ and falls as $k^{-3}$.

The seeding parameters associated with the formation of the disc move the required amplitude within the band of Fig.~\ref{fig:shapes} (see Appendix~\ref{app:seeding} for details). The choices that make the seeding more efficient bring it slightly below the bounds for the very narrow peaks only, while for $\delta=0.3$ and for the broken power laws it remains excluded. The condition of Ref.~\cite{Lodato:2006hw} that the disc does not fragment, which we do not impose, would move it well above the bounds. Furthermore, for the denser clumps discussed above the heating bound alone excludes the required amplitude, for every shape and every seeding and independently of the assumptions on reionisation.

In the setup of the original proposal, i.e.\ Press--Schechter with the sharp-$k$ filter, the scenario survives only marginally (Appendix~\ref{app:ps}). For log-normal peaks the required amplitude reaches the bounds at a single $k_p$, where early reionisation meets heating, while the broken power laws remain excluded. This happens only because the sharp-$k$ filter assigns the power of the peak to the seeding halos and none to the heavier halos that set the early-reionisation bound. With the top-hat filter, instead, the scenario is excluded for either multiplicity function.

\noindent\textbf{Conclusions -- } In this \emph{Letter} we have reassessed whether NQPBHs can be the seeds of the LRDs. Compared to the original proposal~\cite{Qin:2025ymc}, we find the following.
\begin{itemize}
    \item A black hole in most of the hosts of the LRDs requires four orders of magnitude more seeds than there are LRDs, and an amplitude of the enhancement three times larger than the one obtained by matching the number densities.
    \item Once the time that the gas needs to collapse is included, with the Sheth--Tormen mass function and the top-hat filter the required amplitude exceeds what early reionisation, imposed at every redshift, and the heating of UFDs, evaluated for the actual spectrum, allow. A very narrow peak is marginally excluded, while wider peaks and the broken power laws that inflation produces are widely excluded.
    \item The heating bound is purely gravitational, and for clumps as dense as expected for halos that form this early it excludes the scenario by itself. The early-reionisation bound relies instead on the ionising efficiency and on the clumping of the gas at $z\gtrsim30$, which are poorly known, and a narrow peak evades it if recombinations are efficient.
\end{itemize}
We conclude that NQPBHs cannot be the seeds of the LRDs for the spectra that inflation produces, while a narrow peak is excluded only marginally. This does not imply that they do not exist, but that they cannot be the main channel responsible for the LRDs.

We stress, however, that for a narrow peak the margin is smaller than the theoretical uncertainty of the calculation, which no simulation has tested at $z\simeq200$ and whose decisive ingredients are the filter, the time that the gas takes to collapse and its chemistry. In this respect, $N$-body simulations with a narrow enhancement in the spectrum, of the kind performed for extreme density peaks~\cite{Delos:2017thv,Delos:2018ueo} and for primordial black holes~\cite{Inman:2019wvr}, would test the filter, while hydrodynamical simulations with the gas coupled to the CMB would clarify the collapse time, the chemistry and the seeding. Finally, a measurement of the spectral distortions of the CMB with the sensitivity of PIXIE~\cite{Kogut:2011xw} would probe the whole region independently of all these ingredients.

\section*{Acknowledgments}

We thank G. Baltabay, S. Allegrini, V. Vaskonen and H. Veermae for discussions. The work of GP and JU is supported by the Estonian Research Council grants PSG869, KOHTO34, TARISTU24-TK3, TARISTU24-TK10, and the Center of Excellence program TK202 of the Estonian Ministry of Education and Research. A.J.I.'s research is funded by Tamkeen under the NYU Abu Dhabi Research Institute grant ADHPG-AD457. JU acknowledges support from grant RYC2024-049805-I, funded by MICIU/AEI/10.13039/501100011033 and by the European Social Fund Plus (ESF+), and from the Ayudas de Excelencia RYC-MaX 2024 programme of the Spanish National Research Council (CSIC). 
\appendix

\setcounter{secnumdepth}{1}

\section{Comparison with the original proposal}\label{app:ps}
\begin{figure*}[t!]
\centering
\includegraphics[width=\textwidth]{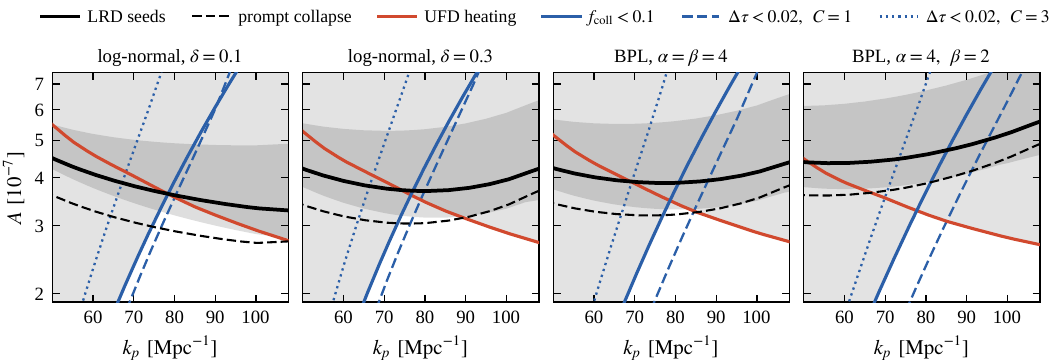}
\caption{Same as Fig.~\ref{fig:shapes}, in the setup of Ref.~\cite{Qin:2025ymc}: Press--Schechter multiplicity function and sharp-$k$ filter with $c_W=2$.}
\label{fig:shapesPS}
\end{figure*}
In this appendix we repeat our analysis in the setup of Ref.~\cite{Qin:2025ymc}, and we discuss the origin of the differences with respect to the results of the main text. The halo abundances of Ref.~\cite{Qin:2025ymc} are reproduced by the Press--Schechter multiplicity function with a sharp-$k$ filter, $W=1$ for $k<k_s(M)$ and zero otherwise, with
\be\label{eq:sharpk}
k_s(M)=\frac{c_W}{r(M)}\,,\quad r(M)=\left(\frac{3M}{4\pi\bar\rho_M}\right)^{1/3},\quad c_W=2\,.
\ee
The two multiplicity functions considered in this work are
\bea\label{eq:fPSST}
f_{\rm PS}&=\frac{\nu\,e^{-\nu^2/2}}{\sqrt{2\pi}\,S}\,,\\
f_{\rm ST}&=A_{\rm ST}\sqrt{\frac{a}{2\pi}}\Big[1+(a\nu^2)^{-p}\Big]\frac{\nu\,e^{-a\nu^2/2}}{S}\,,
\eea
where $\nu\equiv\delta_c/\sqrt S$ and $(A_{\rm ST},a,p)=(0.3222,0.707,0.3)$. In the rest of the calculation we keep the same linear spectrum, seeding prescription and collapse time of the main text, and we evaluate the bounds consistently. In particular, the collapsed fraction of Eq.~\eqref{eq:fcoll} becomes ${\rm erfc}[\delta_c/\sqrt{2S}]$, and for the heating bound we use the limit published for the Press--Schechter abundance~\cite{Graham:2024hah}, which is obtained with a top-hat filter. With the sharp-$k$ filter we find a limit weaker by 10--65\%, so that in this setup the allowed region would be slightly larger.

\begin{figure*}[t!]
\centering
\includegraphics[width=0.9\textwidth]{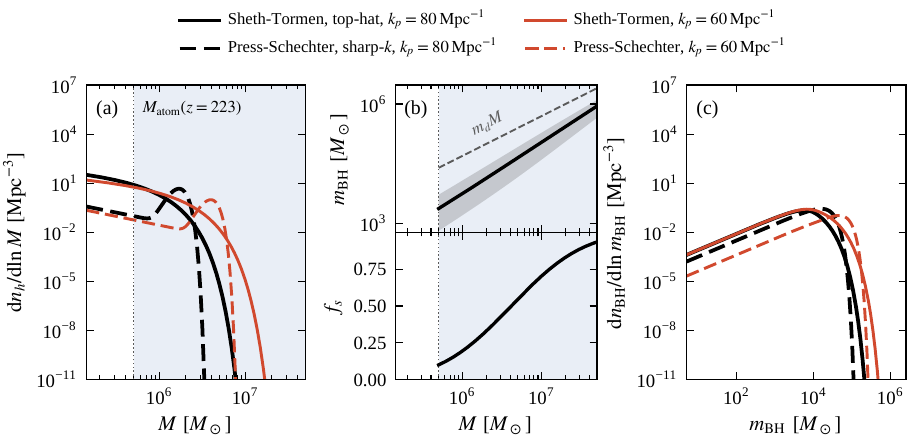}
\caption{From the spectrum to the seeds, at $z=223$. (a) Halo mass function, Eq.~\eqref{eq:hmf}, with the seeding range shaded. (b) Seed mass per host, median and $1\sigma$ band, with the disc mass $m_dM$ (dashed), and occupation $f_s$. (c) Mass function of the seeds, Eq.~\eqref{eq:mass_function}. Solid: our calculation. Dashed: the setup of Ref.~\cite{Qin:2025ymc}. Black: $k_p=80\,{\rm Mpc}^{-1}$ and $A=3.5\times10^{-7}$. Red: the same amplitude at $k_p=60\,{\rm Mpc}^{-1}$.}
\label{fig:bhmassfunction}
\end{figure*}

Let us first discuss the role of the filter. With the sharp-$k$ filter a halo of mass $M$ receives the full power of the peak if $M<M_p$, where
\be\label{eq:Mp}
M_p=\frac{4\pi}{3}\,\bar\rho_M\left(\frac{c_W}{k_p}\right)^3\simeq2.6\times10^6\,M_\odot\left(\frac{80\,{\rm Mpc}^{-1}}{k_p}\right)^3,
\ee
and none of it otherwise. The peak therefore produces halos only below $M_p$ (Fig.~\ref{fig:bhmassfunction}), while with the top-hat filter every mass receives part of the power and the mass function decreases smoothly from the threshold.

We show our results in Fig.~\ref{fig:shapesPS}. For prompt collapse the required amplitude lies below the bounds in a wide range of $k_p$. Once the collapse time is included, for log-normal peaks it only reaches the bounds, where early reionisation meets heating, while the broken power laws remain excluded. With recombinations, the optical-depth bound with $C=1$ nearly coincides with Eq.~\eqref{eq:early}, already for $C=2$ the log-normal peaks are allowed in a range of $k_p$, and the broken power law with $\beta=2$ remains excluded up to $C\simeq5$. The two mixed combinations show that the difference with respect to the main text comes from the filter: with the top-hat filter the scenario is excluded for both multiplicity functions, while with the sharp-$k$ filter and Sheth--Tormen the log-normal peaks are allowed. The broken power laws that fall as $k^{-2}$ are excluded in all four combinations.
The marginal survival with the sharp-$k$ filter is moreover fragile.
\begin{itemize}
\item[i)] The mass associated with the sharp-$k$ filter is defined up to $c_W$. Equating the volumes gives $c_W=(9\pi/2)^{1/3}\simeq2.42$~\cite{Lacey:1993iv}, simulations of warm dark matter give $c_W=2.5$~\cite{Benson:2012su,Schneider:2014rda}, while $c_W=2$ is needed to match Ref.~\cite{Qin:2025ymc}. Since $M_p\propto c_W^3$, with either of the first two values the scenario is excluded also for log-normal peaks.
\item[ii)] The mass function of Ref.~\cite{Qin:2025ymc} is reproduced only with a normalisation of $\sigma$ slightly lower than ours, which agrees with \texttt{CAMB}~\cite{Lewis:1999bs}. With their normalisation the scenario is again excluded.
\item[iii)] For a narrow peak the sharp cut turns the peak into a step in $S(M)$, so that halos slightly lighter and slightly heavier than $M_p$, which enclose comparable overdensities, receive all and none of its power.
\item[iv)] The top-hat filter has its own limitations, since it overpredicts the halos below a small-scale cut-off~\cite{Benson:2012su,Schneider:2013ria,Schneider:2014rda,Leo:2018odn}. Neither filter has been tested against simulations with a narrow peak, the closest being those of extreme peaks at $z\simeq1000$~\cite{Delos:2017thv,Delos:2018ueo} and of cosmologies with primordial black holes~\cite{Inman:2019wvr}.
\end{itemize}

\section{Seeding}\label{app:seeding}
In this appendix we provide more details on the seeding prescription. The mass function of the seeds is given by
\be\label{eq:mass_function}
\frac{\td n_{\rm BH}}{\td\ln m_{\rm BH}}=\int\td\ln M\,f_s(M)\,\frac{\td n_h}{\td\ln M}\,\frac{\td P_{\rm BH}}{\td\ln m_{\rm BH}}\,,
\ee
where $\td P_{\rm BH}/\td\ln m_{\rm BH}$ is the distribution that follows from Eq.~\eqref{eq:spin_mass} for the spins below $\lambda_{\rm max}$. We show the result in Fig.~\ref{fig:bhmassfunction} for $k_p=80\,{\rm Mpc}^{-1}$ and $A=3.5\times10^{-7}$, i.e. the amplitude that the LRDs require. The halos close to the threshold dominate, the seed mass and the occupation grow with the mass of the host, and the mass function of the seeds peaks at a few $10^3\,M_\odot$. Notice that in Ref.~\cite{Qin:2025ymc} every halo with $\lambda<0.02$ turns an order-one fraction of its mass into a black hole, while here $\lambda_{\rm max}$ depends on the halo and only part of the disc reaches the centre. Consequently, our seeds are about two orders of magnitude lighter.

In order to assess the dependence on the seeding parameters, we vary them one at a time: $m_d=j_d$ between half and twice the fiducial value, the latter being the choice of Ref.~\cite{Lodato:2006hw}, $j_d$ alone~\cite{Mo:1997vb}, $Q_c$ between 2 and 3, $T_{\rm gas}$ between $3000$ and $8000\,$K, the median spin $\lambda_0$ between $0.03$ and $0.05$, and $T_{\rm vir}$ by the factor that separates the common conventions. The bands in Figs.~\ref{fig:shapes} and~\ref{fig:shapesPS} are the envelopes of these variations. The parameters enter mainly through $\lambda_{\rm max}\propto m_d^2\,Q_c\,T_{\rm gas}^{-1/2}/j_d$, so that the choices that increase $\lambda_{\rm max}$ lower the required amplitude.

Finally, let us comment on one condition of Ref.~\cite{Lodato:2006hw} that we do not impose. That reference also requires that the disc does not fragment, which confines the seeds to halos very close to the atomic-cooling threshold. We follow instead the premise of the scenario, namely that the gas cannot fragment as long as H$_2$ is suppressed, and we seed every halo above the threshold. Imposing the condition would reduce the number of seeds by about one order of magnitude, and it would move the required amplitude well above the bounds.

\section{The H$_2^+$ channel}\label{app:h2}

The suppression of H$_2$ by the CMB concerns the H$^-$ channel only. Molecular hydrogen can also form through H$_2^+$, by the radiative association of H and H$^+$ followed by charge transfer~\cite{Galli:1998dh}, and at these redshifts the CMB cannot dissociate H$_2^+$ in its lowest vibrational levels. Calculations that include this channel with thermal level populations find that the gas cools through H$_2$ for collapse redshifts of a few hundred~\cite{Hirano:2015wla,Ito:2024mla}. However, they overestimate its efficiency, since H$_2^+$ forms in excited levels that the CMB dissociates before they react~\cite{Hirata:2006bt,Sugimura:2015xia}.

We followed the channel level by level in a one-zone collapse between $z_f$ and $z_J$, including the Compton cooling on the CMB, and we find that the outcome depends on how the gas is heated when the halo virialises. If the gas is brought to $\sim8000\,$K at densities above $\sim10^3\,{\rm cm}^{-3}$ it remains atomic, since collisions destroy H$_2$ as fast as it forms~\cite{Inayoshi:2012zi,Inayoshi:2014rda}. If instead it is compressed without shocks, or heated at the mean density of the halo, it cools through H$_2$ down to the CMB temperature and it would form very massive stars~\cite{Ito:2024mla}. Only hydrodynamical simulations that follow this chemistry can discriminate between the two cases. In this work we assume, as in Ref.~\cite{Qin:2025ymc}, that the collapse is isothermal. If this is not the case, no NQPBH forms.

\section{The seeds that the LRDs prefer}\label{app:lrd}

The model of Ref.~\cite{Urrutia:2026ejd} constrains the seeds through four parameters: seeds of mass $m_{\rm seed}$ form at $z_{\rm seed}$, each with probability $f_{\rm occ}$, in the halos above $M_{\rm seed}$ and in those that cross the threshold $M_{\rm seed}[(1+z)/(1+z_{\rm seed})]^{-3/2}$ later. Marginalising its posterior over all the other parameters, we compare it (in brackets, with $1\sigma$ intervals) with the properties of the NQPBHs,
\bea\label{eq:lrd_compare}
\log_{10}\frac{m_{\rm seed}}{M_\odot}&=3.6^{+0.4}_{-0.6}&&\left[3.0^{+1.2}_{-1.2}\right],\\
\log_{10}f_{\rm occ}&=-0.82\pm0.06&&\left[-1.3^{+0.9}_{-1.2}\right],\\
\log_{10}\frac{M_{\rm atom}(z_{\rm seed})}{M_\odot}&=7.08&&\left[6.7^{+1.3}_{-1.1}\right],\\
z_{\rm seed}&=199\text{--}252&&\left[26^{+10}_{-8}\right].
\eea
Here the seed mass refers to the mass function of the NQPBHs, the occupation is the fraction of the halos above $M_{\rm atom}$ at $z=223$ that pass the spin cut of Eq.~\eqref{eq:spin_mass}, and the threshold of the LRD model scales with redshift as Eq.~\eqref{eq:BL}, which we evaluate at the median $z_{\rm seed}=26$. The first three quantities agree and hardly depend on the spectrum. The redshift does not. However, the prior of Ref.~\cite{Urrutia:2026ejd} ends at $z_{\rm seed}=40$ and the posterior is pushed against that end. Moreover, an earlier seed is equivalent to a later one of the same mass, provided that it does not grow in between.

Notice that the seeds cannot grow much before $z\simeq30$. If they radiated a fraction $\lambda_{\rm E}$ of their Eddington luminosity since their formation, the X-rays that they emit would ionise the gas and contribute to the optical depth of Eq.~\eqref{eq:tau}. Assuming that a tenth of the luminosity is emitted in X-rays, a third of which goes into ionisations, we find that $\Delta\tau$ exceeds the limit adopted in the main text unless $\lambda_{\rm E}\lesssim0.06$. In other words, the NQPBHs would have to remain nearly dormant until $z\simeq30$.

\section{Accuracy of the linear theory}\label{app:linear}

Finally, we comment on the accuracy of the linear matter spectrum in Eq.~\eqref{eq:delta2}. We checked that it agrees with the Boltzmann code \texttt{CAMB}~\cite{Lewis:1999bs} on the scales and redshifts of interest. At $z\simeq200$, however, the baryons have not yet caught up with the dark matter~\cite{Naoz:2005pd}, so that the dark matter alone is more clustered than the total matter that we use, and baryons and radiation modify the collapse threshold $\delta_c$~\cite{Naoz:2006ye}. Furthermore, the relative velocity between baryons and dark matter~\cite{Tseliakhovich:2010bj}, which at these redshifts exceeds the sound speed of the gas, delays the collapse of the gas and it is not included here. Since the seeding halos are rare, the number of seeds is very sensitive to $\sigma$. We stress, however, that the bounds are set by halos of similar mass, so that a change in $\sigma$ shifts the bounds together with the required amplitude.

\bibliographystyle{JHEP}
\bibliography{references}

@article{Davis:2008nn,
    author = "Davis, Andrew J. and Natarajan, Priyamvada",
    title = "{Angular momentum and clustering properties of early dark matter halos}",
    eprint = "0811.3214",
    archivePrefix = "arXiv",
    primaryClass = "astro-ph",
    doi = "10.1111/j.1365-2966.2008.14267.x",
    journal = "Mon. Not. Roy. Astron. Soc.",
    volume = "393",
    pages = "1498",
    year = "2009"
}

@article{Shapiro:1987zz,
    author = "Shapiro, Paul R. and Giroux, Mark L.",
    title = "{Cosmological H II regions and the photoionization of the intergalactic medium}",
    doi = "10.1086/185015",
    journal = "Astrophys. J. Lett.",
    volume = "321",
    pages = "L107--L112",
    year = "1987"
}

@article{Madau:1998cd,
    author = "Madau, Piero and Haardt, Francesco and Rees, Martin J.",
    title = "{Radiative transfer in a clumpy universe. 3. The Nature of cosmological ionizing sources}",
    eprint = "astro-ph/9809058",
    archivePrefix = "arXiv",
    doi = "10.1086/306975",
    journal = "Astrophys. J.",
    volume = "514",
    pages = "648--659",
    year = "1999"
}

@article{Franciolini:2023pbf,
    author = "Franciolini, Gabriele and Iovino, Junior., Antonio and Vaskonen, Ville and Veermae, Hardi",
    title = "{Recent Gravitational Wave Observation by Pulsar Timing Arrays and Primordial Black Holes: The Importance of Non-Gaussianities}",
    eprint = "2306.17149",
    archivePrefix = "arXiv",
    primaryClass = "astro-ph.CO",
    doi = "10.1103/PhysRevLett.131.201401",
    journal = "Phys. Rev. Lett.",
    volume = "131",
    number = "20",
    pages = "201401",
    year = "2023"
}

@article{Leo:2018odn,
    author = "Leo, Matteo and Baugh, Carlton M. and Li, Baojiu and Pascoli, Silvia",
    title = "{A new smooth-$k$ space filter approach to calculate halo abundances}",
    eprint = "1801.02547",
    archivePrefix = "arXiv",
    primaryClass = "astro-ph.CO",
    reportNumber = "IPPP-18-1",
    doi = "10.1088/1475-7516/2018/04/010",
    journal = "JCAP",
    volume = "04",
    pages = "010",
    year = "2018"
}

@article{Byrnes:2018txb,
    author = "Byrnes, Christian T. and Cole, Philippa S. and Patil, Subodh P.",
    title = "{Steepest growth of the power spectrum and primordial black holes}",
    eprint = "1811.11158",
    archivePrefix = "arXiv",
    primaryClass = "astro-ph.CO",
    doi = "10.1088/1475-7516/2019/06/028",
    journal = "JCAP",
    volume = "06",
    pages = "028",
    year = "2019"
}

@article{Benson:2012su,
    author = "Benson, Andrew J. and Farahi, Arya and Cole, Shaun and Moustakas, Leonidas A. and Jenkins, Adrian and Lovell, Mark and Kennedy, Rachel and Helly, John and Frenk, Carlos",
    title = "{Dark Matter Halo Merger Histories Beyond Cold Dark Matter: I - Methods and Application to Warm Dark Matter}",
    eprint = "1209.3018",
    archivePrefix = "arXiv",
    primaryClass = "astro-ph.CO",
    doi = "10.1093/mnras/sts159",
    journal = "Mon. Not. Roy. Astron. Soc.",
    volume = "428",
    pages = "1774",
    year = "2013"
}

@article{Schneider:2013ria,
    author = "Schneider, Aurel and Smith, Robert E. and Reed, Darren",
    title = "{Halo Mass Function and the Free Streaming Scale}",
    eprint = "1303.0839",
    archivePrefix = "arXiv",
    primaryClass = "astro-ph.CO",
    doi = "10.1093/mnras/stt829",
    journal = "Mon. Not. Roy. Astron. Soc.",
    volume = "433",
    pages = "1573",
    year = "2013"
}

@article{Schneider:2014rda,
    author = "Schneider, Aurel",
    title = "{Structure formation with suppressed small-scale perturbations}",
    eprint = "1412.2133",
    archivePrefix = "arXiv",
    primaryClass = "astro-ph.CO",
    doi = "10.1093/mnras/stv1169",
    journal = "Mon. Not. Roy. Astron. Soc.",
    volume = "451",
    number = "3",
    pages = "3117--3130",
    year = "2015"
}

@article{Naoz:2005pd,
    author = "Naoz, Smadar and Barkana, Rennan",
    title = "{Growth of linear perturbations before the era of the first galaxies}",
    eprint = "astro-ph/0503196",
    archivePrefix = "arXiv",
    doi = "10.1111/j.1365-2966.2005.09385.x",
    journal = "Mon. Not. Roy. Astron. Soc.",
    volume = "362",
    pages = "1047--1053",
    year = "2005"
}

@article{Barkana:2000fd,
    author = "Barkana, Rennan and Loeb, Abraham",
    title = "{In the beginning: The First sources of light and the reionization of the Universe}",
    eprint = "astro-ph/0010468",
    archivePrefix = "arXiv",
    doi = "10.1016/S0370-1573(01)00019-9",
    journal = "Phys. Rept.",
    volume = "349",
    pages = "125--238",
    year = "2001"
}

@article{Hirata:2006bt,
    author = "Hirata, Christopher M. and Padmanabhan, Nikhil",
    title = "{Cosmological production of H(2) before the formation of the first galaxies}",
    eprint = "astro-ph/0606437",
    archivePrefix = "arXiv",
    doi = "10.1111/j.1365-2966.2006.10924.x",
    journal = "Mon. Not. Roy. Astron. Soc.",
    volume = "372",
    pages = "1175--1186",
    year = "2006"
}

@article{Seager:1999km,
    author = "Seager, Sara and Sasselov, Dimitar D. and Scott, Douglas",
    title = "{How exactly did the universe become neutral?}",
    eprint = "astro-ph/9912182",
    archivePrefix = "arXiv",
    reportNumber = "UBC-COS-99-07",
    doi = "10.1086/313388",
    journal = "Astrophys. J. Suppl.",
    volume = "128",
    pages = "407--430",
    year = "2000"
}

@article{Naoz:2006ye,
    author = "Naoz, Smadar and Barkana, Rennan",
    title = "{The formation and gas content of high redshift galaxies and minihalos}",
    eprint = "astro-ph/0612004",
    archivePrefix = "arXiv",
    doi = "10.1111/j.1365-2966.2007.11636.x",
    journal = "Mon. Not. Roy. Astron. Soc.",
    volume = "377",
    pages = "667--676",
    year = "2007"
}

@article{Toomre:1964zx,
    author = "Toomre, A.",
    title = "{On the gravitational stability of a disk of stars}",
    doi = "10.1086/147861",
    journal = "Astrophys. J.",
    volume = "139",
    pages = "1217--1238",
    year = "1964"
}

@article{Planck:2018vyg,
    author = "Aghanim, N. and others",
    collaboration = "Planck",
    title = "{Planck 2018 results. VI. Cosmological parameters}",
    eprint = "1807.06209",
    archivePrefix = "arXiv",
    primaryClass = "astro-ph.CO",
    doi = "10.1051/0004-6361/201833910",
    journal = "Astron. Astrophys.",
    volume = "641",
    pages = "A6",
    year = "2020",
    note = "[Erratum: Astron.Astrophys. 652, C4 (2021)]"
}

@article{Eisenstein:1997ik,
    author = "Eisenstein, Daniel J. and Hu, Wayne",
    title = "{Baryonic features in the matter transfer function}",
    eprint = "astro-ph/9709112",
    archivePrefix = "arXiv",
    reportNumber = "IASSNS-AST-97-51",
    doi = "10.1086/305424",
    journal = "Astrophys. J.",
    volume = "496",
    pages = "605",
    year = "1998"
}

@article{Sheth:1999su,
    author = "Sheth, Ravi K. and Mo, H. J. and Tormen, Giuseppe",
    title = "{Ellipsoidal collapse and an improved model for the number and spatial distribution of dark matter haloes}",
    eprint = "astro-ph/9907024",
    archivePrefix = "arXiv",
    doi = "10.1046/j.1365-8711.2001.04006.x",
    journal = "Mon. Not. Roy. Astron. Soc.",
    volume = "323",
    pages = "1",
    year = "2001"
}

@article{Sheth:2001dp,
    author = "Sheth, Ravi K. and Tormen, Giuseppe",
    title = "{An Excursion Set Model of Hierarchical Clustering : Ellipsoidal Collapse and the Moving Barrier}",
    eprint = "astro-ph/0105113",
    archivePrefix = "arXiv",
    reportNumber = "FERMILAB-PUB-01-061-A",
    doi = "10.1046/j.1365-8711.2002.04950.x",
    journal = "Mon. Not. Roy. Astron. Soc.",
    volume = "329",
    pages = "61",
    year = "2002"
}

@article{Lewis:1999bs,
    author = "Lewis, Antony and Challinor, Anthony and Lasenby, Anthony",
    title = "{Efficient computation of CMB anisotropies in closed FRW models}",
    eprint = "astro-ph/9911177",
    archivePrefix = "arXiv",
    doi = "10.1086/309179",
    journal = "Astrophys. J.",
    volume = "538",
    pages = "473--476",
    year = "2000"
}

@article{Reed:2006rw,
    author = "Reed, Darren and Bower, Richard and Frenk, Carlos and Jenkins, Adrian and Theuns, Tom",
    title = "{The halo mass function from the dark ages through the present day}",
    eprint = "astro-ph/0607150",
    archivePrefix = "arXiv",
    doi = "10.1111/j.1365-2966.2006.11204.x",
    journal = "Mon. Not. Roy. Astron. Soc.",
    volume = "374",
    pages = "2--15",
    year = "2007"
}

@article{Delos:2018ueo,
    author = "Delos, M. Sten and Erickcek, Adrienne L. and Bailey, Avery P. and Alvarez, Marcelo A.",
    title = "{Density profiles of ultracompact minihalos: Implications for constraining the primordial power spectrum}",
    eprint = "1806.07389",
    archivePrefix = "arXiv",
    primaryClass = "astro-ph.CO",
    doi = "10.1103/PhysRevD.98.063527",
    journal = "Phys. Rev. D",
    volume = "98",
    number = "6",
    pages = "063527",
    year = "2018"
}

@article{Inman:2019wvr,
    author = {Inman, Derek and Ali-Ha{\"\i}moud, Yacine},
    title = "{Early structure formation in primordial black hole cosmologies}",
    eprint = "1907.08129",
    archivePrefix = "arXiv",
    primaryClass = "astro-ph.CO",
    doi = "10.1103/PhysRevD.100.083528",
    journal = "Phys. Rev. D",
    volume = "100",
    number = "8",
    pages = "083528",
    year = "2019"
}

@article{Graham:2023unf,
    author = "Graham, Peter W. and Ramani, Harikrishnan",
    title = "{Constraints on dark matter from dynamical heating of stars in ultrafaint dwarfs. I. MACHOs and primordial black holes}",
    eprint = "2311.07654",
    archivePrefix = "arXiv",
    primaryClass = "hep-ph",
    doi = "10.1103/PhysRevD.110.075011",
    journal = "Phys. Rev. D",
    volume = "110",
    number = "7",
    pages = "075011",
    year = "2024"
}

@article{Kogut:2011xw,
    author = "Kogut, A. and others",
    title = "{The Primordial Inflation Explorer (PIXIE): A Nulling Polarimeter for Cosmic Microwave Background Observations}",
    eprint = "1105.2044",
    archivePrefix = "arXiv",
    primaryClass = "astro-ph.CO",
    doi = "10.1088/1475-7516/2011/07/025",
    journal = "JCAP",
    volume = "07",
    pages = "025",
    year = "2011"
}

@article{Lukic:2007fc,
    author = "Lukic, Zarija and Heitmann, Katrin and Habib, Salman and Bashinsky, Sergei and Ricker, Paul M.",
    title = "{The Halo Mass Function: High Redshift Evolution and Universality}",
    eprint = "astro-ph/0702360",
    archivePrefix = "arXiv",
    reportNumber = "LA-UR-06-0847",
    doi = "10.1086/523083",
    journal = "Astrophys. J.",
    volume = "671",
    pages = "1160--1181",
    year = "2007"
}

@article{Delos:2017thv,
    author = "Delos, M. Sten and Erickcek, Adrienne L. and Bailey, Avery P. and Alvarez, Marcelo A.",
    title = "{Are ultracompact minihalos really ultracompact?}",
    eprint = "1712.05421",
    archivePrefix = "arXiv",
    primaryClass = "astro-ph.CO",
    doi = "10.1103/PhysRevD.97.041303",
    journal = "Phys. Rev. D",
    volume = "97",
    number = "4",
    pages = "041303",
    year = "2018"
}

@article{Lodato:2006hw,
    author = "Lodato, Giuseppe and Natarajan, Priya",
    title = "{Supermassive black hole formation during the assembly of pre-galactic discs}",
    eprint = "astro-ph/0606159",
    archivePrefix = "arXiv",
    doi = "10.1111/j.1365-2966.2006.10801.x",
    journal = "Mon. Not. Roy. Astron. Soc.",
    volume = "371",
    pages = "1813--1823",
    year = "2006"
}

@article{Graham:2024hah,
    author = "Graham, Peter W. and Ramani, Harikrishnan",
    title = "{Constraints on dark matter from dynamical heating of stars in ultrafaint dwarfs. II. Substructure and the primordial power spectrum}",
    eprint = "2404.01378",
    archivePrefix = "arXiv",
    primaryClass = "hep-ph",
    doi = "10.1103/PhysRevD.110.075012",
    journal = "Phys. Rev. D",
    volume = "110",
    number = "7",
    pages = "075012",
    year = "2024"
}

@article{Sheth:1999mn,
    author = "Sheth, Ravi K. and Tormen, Giuseppe",
    title = "{Large scale bias and the peak background split}",
    eprint = "astro-ph/9901122",
    archivePrefix = "arXiv",
    doi = "10.1046/j.1365-8711.1999.02692.x",
    journal = "Mon. Not. Roy. Astron. Soc.",
    volume = "308",
    pages = "119",
    year = "1999"
}

@article{Bond:1990iw,
    author = "Bond, J. R. and Cole, S. and Efstathiou, G. and Kaiser, Nick",
    title = "{Excursion set mass functions for hierarchical Gaussian fluctuations}",
    reportNumber = "CFPA-TH-90-015",
    doi = "10.1086/170520",
    journal = "Astrophys. J.",
    volume = "379",
    pages = "440",
    year = "1991"
}

@article{Lacey:1993iv,
    author = "Lacey, Cedric G. and Cole, Shaun",
    title = "{Merger rates in hierarchical models of galaxy formation}",
    journal = "Mon. Not. Roy. Astron. Soc.",
    volume = "262",
    pages = "627--649",
    year = "1993"
}

@article{Qin:2025ymc,
    author = "Qin, Wenzer and Kumar, Soubhik and Natarajan, Priyamvada and Weiner, Neal",
    title = "{Not-Quite-Primordial Black Holes}",
    eprint = "2506.13858",
    archivePrefix = "arXiv",
    primaryClass = "astro-ph.CO",
    doi = "10.1103/zfjm-8fnt",
    journal = "Phys. Rev. Lett.",
    volume = "137",
    number = "11",
    pages = "111004",
    year = "2026"
}

@article{Wolcott-Green:2016grm,
    author = "Wolcott-Green, J. and Haiman, Z. and Bryan, G. L.",
    title = "{Beyond Jcrit: a critical curve for suppression of H2-cooling in protogalaxies}",
    eprint = "1609.02142",
    archivePrefix = "arXiv",
    primaryClass = "astro-ph.GA",
    doi = "10.1093/mnras/stx167",
    journal = "Mon. Not. Roy. Astron. Soc.",
    volume = "469",
    number = "3",
    pages = "3329--3336",
    year = "2017"
}

@article{Nandal:2026chi,
    author = "Nandal, Devesh and Chilingarian, Igor V. and Nagele, Chris and Chisholm, John and Bauer, Franz E. and Loeb, Abraham",
    title = "{Pulsational Mass Loss from Supermassive Stars Creates the Compact Shells of Little Red Dots}",
    eprint = "2604.19988",
    archivePrefix = "arXiv",
    primaryClass = "astro-ph.HE",
    doi = "10.3847/2041-8213/ae82f3",
    journal = "Astrophys. J. Lett.",
    volume = "1006",
    number = "1",
    pages = "L21",
    year = "2026"
}

@article{Habouzit:2016nyf,
    author = "Habouzit, Melanie and Volonteri, Marta and Latif, Muhammad and Dubois, Yohan and Peirani, Sebastien",
    title = "{On the number density of 'direct collapse' black hole seeds}",
    eprint = "1601.00557",
    archivePrefix = "arXiv",
    primaryClass = "astro-ph.GA",
    doi = "10.1093/mnras/stw1924",
    journal = "Mon. Not. Roy. Astron. Soc.",
    volume = "463",
    number = "1",
    pages = "529--540",
    year = "2016"
}

@article{Haemmerle:2019ugt,
    author = "Haemmerl{\'e}, L. and Meynet, G. and Mayer, L. and Klessen, R. S. and Woods, T. E. and Heger, A.",
    title = "{Maximally accreting supermassive stars: a fundamental limit imposed by hydrostatic equilibrium}",
    eprint = "1910.04776",
    archivePrefix = "arXiv",
    primaryClass = "astro-ph.SR",
    doi = "10.1051/0004-6361/201936716",
    journal = "Astron. Astrophys.",
    volume = "632",
    pages = "L2",
    year = "2019"
}

@article{Chon:2016nmh,
    author = "Chon, Sunmyon and Hirano, Shingo and Hosokawa, Takashi and Yoshida, Naoki",
    title = "{Cosmological Simulations of Early Black Hole Formation: Halo Mergers, Tidal Disruption, and the Conditions for Direct Collapse}",
    eprint = "1603.08923",
    archivePrefix = "arXiv",
    primaryClass = "astro-ph.GA",
    doi = "10.3847/0004-637X/832/2/134",
    journal = "Astrophys. J.",
    volume = "832",
    number = "2",
    pages = "134",
    year = "2016"
}

@article{Gouttenoire:2023nzr,
    author = "Gouttenoire, Yann and Trifinopoulos, Sokratis and Valogiannis, Georgios and Vanvlasselaer, Miguel",
    title = "{Scrutinizing the primordial black hole interpretation of PTA gravitational waves and JWST early galaxies}",
    eprint = "2307.01457",
    archivePrefix = "arXiv",
    primaryClass = "astro-ph.CO",
    doi = "10.1103/PhysRevD.109.123002",
    journal = "Phys. Rev. D",
    volume = "109",
    number = "12",
    pages = "123002",
    year = "2024"
}

@article{Inayoshi:2019fun,
    author = "Inayoshi, Kohei and Visbal, Eli and Haiman, Zolt{\'a}n",
    title = "{The Assembly of the First Massive Black Holes}",
    eprint = "1911.05791",
    archivePrefix = "arXiv",
    primaryClass = "astro-ph.GA",
    doi = "10.1146/annurev-astro-120419-014455",
    journal = "Ann. Rev. Astron. Astrophys.",
    volume = "58",
    pages = "27--97",
    year = "2020"
}

@article{Hutsi:2022fzw,
    author = {H{\"u}tsi, Gert and Raidal, Martti and Urrutia, Juan and Vaskonen, Ville and Veerm{\"a}e, Hardi},
    title = "{Did JWST observe imprints of axion miniclusters or primordial black holes?}",
    eprint = "2211.02651",
    archivePrefix = "arXiv",
    primaryClass = "astro-ph.CO",
    doi = "10.1103/PhysRevD.107.043502",
    journal = "Phys. Rev. D",
    volume = "107",
    number = "4",
    pages = "043502",
    year = "2023"
}

@article{Gebhardt:2000fk,
    author = "Gebhardt, Karl and others",
    title = "{A Relationship between nuclear black hole mass and galaxy velocity dispersion}",
    eprint = "astro-ph/0006289",
    archivePrefix = "arXiv",
    doi = "10.1086/312840",
    journal = "Astrophys. J. Lett.",
    volume = "539",
    pages = "L13",
    year = "2000"
}

@article{Cyr:2025tkt,
    author = "Cyr, Bryce",
    title = "{Not-quite-primordial black holes seeded by cosmic string loops}",
    eprint = "2507.17833",
    archivePrefix = "arXiv",
    primaryClass = "astro-ph.CO",
    month = "7",
    year = "2025"
}

@article{Umeda:2016smj,
    author = "Umeda, Hideyuki and Hosokawa, Takashi and Omukai, Kazuyuki and Yoshida, Naoki",
    title = "{The Final Fates of Accreting Supermassive Stars}",
    eprint = "1609.04457",
    archivePrefix = "arXiv",
    primaryClass = "astro-ph.SR",
    doi = "10.3847/2041-8205/830/2/L34",
    journal = "Astrophys. J. Lett.",
    volume = "830",
    number = "2",
    pages = "L34",
    year = "2016"
}

@article{Volonteri:2021sfo,
    author = "Volonteri, Marta and Habouzit, Melanie and Colpi, Monica",
    title = "{The origins of massive black holes}",
    eprint = "2110.10175",
    archivePrefix = "arXiv",
    primaryClass = "astro-ph.GA",
    doi = "10.1038/s42254-021-00364-9",
    journal = "Nature Rev. Phys.",
    volume = "3",
    number = "11",
    pages = "732--743",
    year = "2021"
}

@article{Magorrian:1997hw,
    author = "Magorrian, John and others",
    title = "{The Demography of massive dark objects in galaxy centers}",
    eprint = "astro-ph/9708072",
    archivePrefix = "arXiv",
    reportNumber = "CITA-97-28",
    doi = "10.1086/300353",
    journal = "Astron. J.",
    volume = "115",
    pages = "2285",
    year = "1998"
}

@article{Tseliakhovich:2010bj,
    author = "Tseliakhovich, Dmitriy and Hirata, Christopher",
    title = "{Relative velocity of dark matter and baryonic fluids and the formation of the first structures}",
    eprint = "1005.2416",
    archivePrefix = "arXiv",
    primaryClass = "astro-ph.CO",
    doi = "10.1103/PhysRevD.82.083520",
    journal = "Phys. Rev. D",
    volume = "82",
    pages = "083520",
    year = "2010"
}

@article{Regan:2024wsu,
    author = "Regan, John and Volonteri, Marta",
    title = "{Massive Black Hole Seeds}",
    eprint = "2405.17975",
    archivePrefix = "arXiv",
    primaryClass = "astro-ph.GA",
    doi = "10.33232/001c.123239",
    journal = "Open J. Astrophys.",
    volume = "7",
    pages = "123239",
    year = "2024"
}

@article{Bromm:2002hb,
    author = "Bromm, Volker and Loeb, Abraham",
    title = "{Formation of the first supermassive black holes}",
    eprint = "astro-ph/0212400",
    archivePrefix = "arXiv",
    doi = "10.1086/377529",
    journal = "Astrophys. J.",
    volume = "596",
    pages = "34--46",
    year = "2003"
}

@article{Latif:2016qau,
    author = "Latif, Muhammad A. and Ferrara, Andrea",
    title = "{Formation of supermassive black hole seeds}",
    eprint = "1605.07391",
    archivePrefix = "arXiv",
    primaryClass = "astro-ph.GA",
    doi = "10.1017/pasa.2016.41",
    journal = "Publ. Astron. Soc. Austral.",
    volume = "33",
    pages = "e051",
    year = "2016"
}

@article{Parashari:2023cui,
    author = "Parashari, Priyank and Laha, Ranjan",
    title = "{Primordial power spectrum in light of JWST observations of high redshift galaxies}",
    eprint = "2305.00999",
    archivePrefix = "arXiv",
    primaryClass = "astro-ph.CO",
    doi = "10.1093/mnrasl/slad107",
    journal = "Mon. Not. Roy. Astron. Soc.",
    volume = "526",
    number = "1",
    pages = "L63--L69",
    year = "2023"
}

@article{Omukai:2000ic,
    author = "Omukai, Kazuyuki",
    title = "{Primordial star formation under far-ultraviolet radiation}",
    eprint = "astro-ph/0011446",
    archivePrefix = "arXiv",
    reportNumber = "NAOJ-TH-AP-2000",
    doi = "10.1086/318296",
    journal = "Astrophys. J.",
    volume = "546",
    pages = "635",
    year = "2001"
}

@article{Hirano:2023auh,
    author = "Hirano, Shingo and Yoshida, Naoki",
    title = "{Early Structure Formation from Primordial Density Fluctuations with a Blue, Tilted Power Spectrum: High-redshift Galaxies}",
    eprint = "2306.11993",
    archivePrefix = "arXiv",
    primaryClass = "astro-ph.GA",
    doi = "10.3847/1538-4357/ad22e0",
    journal = "Astrophys. J.",
    volume = "963",
    number = "1",
    pages = "2",
    year = "2024"
}

@article{Zwick:2025eik,
    author = "Zwick, Lorenz and Tiede, Christopher and Mayer, Lucio",
    title = "{Little Red Dots as Self-gravitating Disks Accreting on Supermassive Stars: Spectral Appearance and Formation Pathway of the Progenitors to Direct Collapse Black Holes}",
    eprint = "2507.22014",
    archivePrefix = "arXiv",
    primaryClass = "astro-ph.GA",
    doi = "10.3847/1538-4357/ae4d47",
    journal = "Astrophys. J.",
    volume = "1002",
    number = "1",
    pages = "7",
    year = "2026"
}

@article{Belczynski:2016obo,
    author = "Belczynski, Krzysztof and Holz, Daniel E. and Bulik, Tomasz and O'Shaughnessy, Richard",
    title = "{The first gravitational-wave source from the isolated evolution of two 40-100 Msun stars}",
    eprint = "1602.04531",
    archivePrefix = "arXiv",
    primaryClass = "astro-ph.HE",
    doi = "10.1038/nature18322",
    journal = "Nature",
    volume = "534",
    pages = "512",
    year = "2016"
}

@article{Hosokawa:2012uq,
    author = "Hosokawa, Takashi and Omukai, Kazuyuki and Yorke, Harold W.",
    title = "{Rapidly Accreting Supergiant Protostars: Embryos of Supermassive Black Holes?}",
    eprint = "1203.2613",
    archivePrefix = "arXiv",
    primaryClass = "astro-ph.CO",
    doi = "10.1088/0004-637X/756/1/93",
    journal = "Astrophys. J.",
    volume = "756",
    pages = "93",
    year = "2012"
}

@article{Bett:2006zy,
    author = "Bett, Philip and Eke, Vincent and Frenk, Carlos S. and Jenkins, Adrian and Helly, John and Navarro, Julio",
    title = "{The spin and shape of dark matter haloes in the Millennium simulation of a lambda-CDM universe}",
    eprint = "astro-ph/0608607",
    archivePrefix = "arXiv",
    doi = "10.1111/j.1365-2966.2007.11432.x",
    journal = "Mon. Not. Roy. Astron. Soc.",
    volume = "376",
    pages = "215--232",
    year = "2007"
}

@article{Begelman:2025upi,
    author = "Begelman, Mitchell C. and Dexter, Jason",
    title = "{Little Red Dots as Late-stage Quasi-stars}",
    eprint = "2507.09085",
    archivePrefix = "arXiv",
    primaryClass = "astro-ph.GA",
    doi = "10.3847/1538-4357/ae274a",
    journal = "Astrophys. J.",
    volume = "996",
    number = "1",
    pages = "48",
    year = "2026"
}

@article{Press:1973iz,
    author = "Press, William H. and Schechter, Paul",
    title = "{Formation of galaxies and clusters of galaxies by selfsimilar gravitational condensation}",
    doi = "10.1086/152650",
    journal = "Astrophys. J.",
    volume = "187",
    pages = "425--438",
    year = "1974"
}

@article{Begelman:2009ty,
    author = "Begelman, Mitchell C.",
    title = "{Evolution of supermassive stars as a pathway to black hole formation}",
    eprint = "0910.4398",
    archivePrefix = "arXiv",
    primaryClass = "astro-ph.CO",
    doi = "10.1111/j.1365-2966.2009.15916.x",
    journal = "Mon. Not. Roy. Astron. Soc.",
    volume = "402",
    pages = "673",
    year = "2010"
}

@article{Spaans:2006ur,
    author = "Spaans, Marco and Silk, Joseph",
    title = "{Pregalactic black hole formation with an atomic hydrogen equation of state}",
    eprint = "astro-ph/0601714",
    archivePrefix = "arXiv",
    doi = "10.1086/508444",
    journal = "Astrophys. J.",
    volume = "652",
    pages = "902--906",
    year = "2006"
}

@article{Woods:2017bhg,
    author = "Woods, T. E. and Heger, Alexander and Whalen, Daniel J. and Haemmerle, Lionel and Klessen, Ralf S.",
    title = "{On the Maximum Mass of Accreting Primordial Supermassive Stars}",
    eprint = "1703.07480",
    archivePrefix = "arXiv",
    primaryClass = "astro-ph.SR",
    doi = "10.3847/2041-8213/aa7412",
    journal = "Astrophys. J. Lett.",
    volume = "842",
    number = "1",
    pages = "L6",
    year = "2017"
}

@article{Ferrarese:2000se,
    author = "Ferrarese, Laura and Merritt, David",
    title = "{A Fundamental relation between supermassive black holes and their host galaxies}",
    eprint = "astro-ph/0006053",
    archivePrefix = "arXiv",
    doi = "10.1086/312838",
    journal = "Astrophys. J. Lett.",
    volume = "539",
    pages = "L9",
    year = "2000"
}

@article{Hosokawa:2013mba,
    author = "Hosokawa, Takashi and Yorke, Harold W. and Inayoshi, Kohei and Omukai, Kazuyuki and Yoshida, Naoki",
    title = "{Formation of Primordial Supermassive Stars by Rapid Mass Accretion}",
    eprint = "1308.4457",
    archivePrefix = "arXiv",
    primaryClass = "astro-ph.SR",
    doi = "10.1088/0004-637X/778/2/178",
    journal = "Astrophys. J.",
    volume = "778",
    pages = "178",
    year = "2013"
}

@article{Mandel:2018hfr,
    author = "Mandel, Ilya and Farmer, Alison",
    title = "{Merging stellar-mass binary black holes}",
    eprint = "1806.05820",
    archivePrefix = "arXiv",
    primaryClass = "astro-ph.HE",
    doi = "10.1016/j.physrep.2022.01.003",
    journal = "Phys. Rept.",
    volume = "955",
    pages = "1--24",
    year = "2022"
}

@article{Woods:2018lty,
    author = "Woods, Tyrone E. and others",
    title = "{Titans of the Early Universe: The Prato Statement on the Origin of the First Supermassive Black Holes}",
    eprint = "1810.12310",
    archivePrefix = "arXiv",
    primaryClass = "astro-ph.GA",
    doi = "10.1017/pasa.2019.14",
    journal = "Publ. Astron. Soc. Austral.",
    volume = "36",
    pages = "e027",
    year = "2019"
}

@article{Volonteri:2010wz,
    author = "Volonteri, Marta",
    title = "{Formation of Supermassive Black Holes}",
    eprint = "1003.4404",
    archivePrefix = "arXiv",
    primaryClass = "astro-ph.CO",
    doi = "10.1007/s00159-010-0029-x",
    journal = "Astron. Astrophys. Rev.",
    volume = "18",
    pages = "279--315",
    year = "2010"
}

@article{Regan:2008rv,
    author = "Regan, John A. and Haehnelt, Martin G.",
    title = "{Pathways to massive black holes and compact star clusters in pre-galactic dark matter haloes with virial temperatures {\ensuremath{>}} 10000K}",
    eprint = "0810.2802",
    archivePrefix = "arXiv",
    primaryClass = "astro-ph",
    doi = "10.1111/j.1365-2966.2009.14579.x",
    journal = "Mon. Not. Roy. Astron. Soc.",
    volume = "396",
    pages = "343",
    year = "2009"
}

@article{Sugimura:2014sqa,
    author = "Sugimura, Kazuyuki and Omukai, Kazuyuki and Inoue, Akio K.",
    title = "{The critical radiation intensity for direct collapse black hole formation: dependence on the radiation spectral shape}",
    eprint = "1407.4039",
    archivePrefix = "arXiv",
    primaryClass = "astro-ph.GA",
    doi = "10.1093/mnras/stu1778",
    journal = "Mon. Not. Roy. Astron. Soc.",
    volume = "445",
    number = "1",
    pages = "544--553",
    year = "2014"
}

@article{Begelman:2006db,
    author = "Begelman, Mitchell C. and Volonteri, Marta and Rees, Martin J.",
    title = "{Formation of supermassive black holes by direct collapse in pregalactic halos}",
    eprint = "astro-ph/0602363",
    archivePrefix = "arXiv",
    doi = "10.1111/j.1365-2966.2006.10467.x",
    journal = "Mon. Not. Roy. Astron. Soc.",
    volume = "370",
    pages = "289--298",
    year = "2006"
}

@article{Loeb:1994wv,
    author = "Loeb, Abraham and Rasio, Frederic A.",
    title = "{Collapse of primordial gas clouds and the formation of quasar black holes}",
    eprint = "astro-ph/9401026",
    archivePrefix = "arXiv",
    reportNumber = "IASSNS-AST-94-3",
    doi = "10.1086/174548",
    journal = "Astrophys. J.",
    volume = "432",
    pages = "52",
    year = "1994"
}

@article{Rees:1984si,
    author = "Rees, Martin J.",
    title = "{Black Hole Models for Active Galactic Nuclei}",
    doi = "10.1146/annurev.aa.22.090184.002351",
    journal = "Ann. Rev. Astron. Astrophys.",
    volume = "22",
    pages = "471--506",
    year = "1984"
}

@article{Galli:1998dh,
    author = "Galli, Daniele and Palla, Francesco",
    title = "{The Chemistry of the early universe}",
    eprint = "astro-ph/9803315",
    archivePrefix = "arXiv",
    journal = "Astron. Astrophys.",
    volume = "335",
    pages = "403--420",
    year = "1998"
}

@article{Mo:1997vb,
    author = "Mo, H. J. and Mao, Shude and White, Simon D. M.",
    title = "{The Formation of galactic disks}",
    eprint = "astro-ph/9707093",
    archivePrefix = "arXiv",
    doi = "10.1046/j.1365-8711.1998.01227.x",
    journal = "Mon. Not. Roy. Astron. Soc.",
    volume = "295",
    pages = "319",
    year = "1998"
}

@article{Dijkstra:2008jk,
    author = "Dijkstra, Mark and Haiman, Zoltan and Mesinger, Andrei and Wyithe, Stuart",
    title = "{Fluctuations in the High-Redshift Lyman-Werner Background: Close Halo Pairs as the Origin of Supermassive Black Holes}",
    eprint = "0810.0014",
    archivePrefix = "arXiv",
    primaryClass = "astro-ph",
    doi = "10.1111/j.1365-2966.2008.14031.x",
    journal = "Mon. Not. Roy. Astron. Soc.",
    volume = "391",
    pages = "1961",
    year = "2008"
}

@article{Shang:2009ij,
    author = "Shang, Cien and Bryan, Greg and Haiman, Zoltan",
    title = "{Supermassive Black Hole Formation by Direct Collapse: Keeping Protogalactic Gas H{\_}2--Free in Dark Matter Halos with Virial Temperatures T{\_}vir {\ensuremath{>}}{\textasciitilde} 10{\textasciicircum}4 K}",
    eprint = "0906.4773",
    archivePrefix = "arXiv",
    primaryClass = "astro-ph.CO",
    doi = "10.1111/j.1365-2966.2009.15960.x",
    journal = "Mon. Not. Roy. Astron. Soc.",
    volume = "402",
    pages = "1249",
    year = "2010"
}

@article{Abel:1996kh,
    author = "Abel, Tom and Anninos, Peter and Zhang, Yu and Norman, Michael L.",
    title = "{Modeling primordial gas in numerical cosmology}",
    eprint = "astro-ph/9608040",
    archivePrefix = "arXiv",
    doi = "10.1016/S1384-1076(97)00010-9",
    journal = "New Astron.",
    volume = "2",
    pages = "181--207",
    year = "1997"
}

@article{Shibata:2002br,
    author = "Shibata, Masaru and Shapiro, Stuart L.",
    title = "{Collapse of a rotating supermassive star to a supermassive black hole: Fully relativistic simulations}",
    eprint = "astro-ph/0205091",
    archivePrefix = "arXiv",
    doi = "10.1086/341516",
    journal = "Astrophys. J. Lett.",
    volume = "572",
    pages = "L39--L44",
    year = "2002"
}

@article{LIGOScientific:2018mvr,
    author = "Abbott, B. P. and others",
    collaboration = "LIGO Scientific, Virgo",
    title = "{GWTC-1: A Gravitational-Wave Transient Catalog of Compact Binary Mergers Observed by LIGO and Virgo during the First and Second Observing Runs}",
    eprint = "1811.12907",
    archivePrefix = "arXiv",
    primaryClass = "astro-ph.HE",
    reportNumber = "LIGO-P1800307",
    doi = "10.1103/PhysRevX.9.031040",
    journal = "Phys. Rev. X",
    volume = "9",
    number = "3",
    pages = "031040",
    year = "2019"
}

@article{Agarwal:2012qm,
    author = "Agarwal, Bhaskar and Khochfar, Sadegh and Johnson, Jarrett L. and Neistein, Eyal and Vecchia, Claudio Dalla and Livio, Mario",
    title = "{Ubiquitous seeding of supermassive black holes by direct collapse}",
    eprint = "1205.6464",
    archivePrefix = "arXiv",
    primaryClass = "astro-ph.CO",
    doi = "10.1111/j.1365-2966.2012.21651.x",
    journal = "Mon. Not. Roy. Astron. Soc.",
    volume = "425",
    pages = "2854",
    year = "2012"
}

@article{LIGOScientific:2025slb,
    author = "Abac, A. G. and others",
    collaboration = "LIGO Scientific, VIRGO, KAGRA",
    title = "{GWTC-4.0: Updating the Gravitational-Wave Transient Catalog with Observations from the First Part of the Fourth LIGO-Virgo-KAGRA Observing Run}",
    eprint = "2508.18082",
    archivePrefix = "arXiv",
    primaryClass = "gr-qc",
    reportNumber = "LIGO-P2400386",
    doi = "10.3847/2041-8213/ae2c74",
    journal = "Astrophys. J. Lett.",
    volume = "1004",
    number = "2",
    pages = "L22",
    year = "2026"
}

@article{GRAVITY:2018ofz,
    author = "Abuter, R. and others",
    collaboration = "GRAVITY",
    title = "{Detection of the gravitational redshift in the orbit of the star S2 near the Galactic centre massive black hole}",
    eprint = "1807.09409",
    archivePrefix = "arXiv",
    primaryClass = "astro-ph.GA",
    doi = "10.1051/0004-6361/201833718",
    journal = "Astron. Astrophys.",
    volume = "615",
    pages = "L15",
    year = "2018"
}

@article{EventHorizonTelescope:2019dse,
    author = "Akiyama, Kazunori and others",
    collaboration = "Event Horizon Telescope",
    title = "{First M87 Event Horizon Telescope Results. I. The Shadow of the Supermassive Black Hole}",
    eprint = "1906.11238",
    archivePrefix = "arXiv",
    primaryClass = "astro-ph.GA",
    doi = "10.3847/2041-8213/ab0ec7",
    journal = "Astrophys. J. Lett.",
    volume = "875",
    pages = "L1",
    year = "2019"
}

@article{KAGRA:2021vkt,
    author = "Abbott, R. and others",
    collaboration = "KAGRA, VIRGO, LIGO Scientific",
    title = "{GWTC-3: Compact Binary Coalescences Observed by LIGO and Virgo during the Second Part of the Third Observing Run}",
    eprint = "2111.03606",
    archivePrefix = "arXiv",
    primaryClass = "gr-qc",
    reportNumber = "LIGO-P2000318",
    doi = "10.1103/PhysRevX.13.041039",
    journal = "Phys. Rev. X",
    volume = "13",
    number = "4",
    pages = "041039",
    year = "2023"
}

@article{LIGOScientific:2020ibl,
    author = "Abbott, R. and others",
    collaboration = "LIGO Scientific, Virgo",
    title = "{GWTC-2: Compact Binary Coalescences Observed by LIGO and Virgo During the First Half of the Third Observing Run}",
    eprint = "2010.14527",
    archivePrefix = "arXiv",
    primaryClass = "gr-qc",
    reportNumber = "P2000061",
    doi = "10.1103/PhysRevX.11.021053",
    journal = "Phys. Rev. X",
    volume = "11",
    pages = "021053",
    year = "2021"
}

@article{LIGOScientific:2016aoc,
    author = "Abbott, B. P. and others",
    collaboration = "LIGO Scientific, Virgo",
    title = "{Observation of Gravitational Waves from a Binary Black Hole Merger}",
    eprint = "1602.03837",
    archivePrefix = "arXiv",
    primaryClass = "gr-qc",
    reportNumber = "LIGO-P150914",
    doi = "10.1103/PhysRevLett.116.061102",
    journal = "Phys. Rev. Lett.",
    volume = "116",
    number = "6",
    pages = "061102",
    year = "2016"
}

@article{EventHorizonTelescope:2022wkp,
    author = "Akiyama, Kazunori and others",
    collaboration = "Event Horizon Telescope",
    title = "{First Sagittarius A* Event Horizon Telescope Results. I. The Shadow of the Supermassive Black Hole in the Center of the Milky Way}",
    eprint = "2311.08680",
    archivePrefix = "arXiv",
    primaryClass = "astro-ph.HE",
    doi = "10.3847/2041-8213/ac6674",
    journal = "Astrophys. J. Lett.",
    volume = "930",
    number = "2",
    pages = "L12",
    year = "2022"
}

@ARTICLE{2023Natur.616..266L,
       author = {{Labb{\'e}}, Ivo and {van Dokkum}, Pieter and {Nelson}, Erica and others},
        title = "{A population of red candidate massive galaxies {\textasciitilde}600 Myr after the Big Bang}",
      journal = {\nat}, year = 2023, volume = {616}, pages = {266-269}, doi = {10.1038/s41586-023-05786-2},
archivePrefix = {arXiv}, eprint = {2207.12446}, primaryClass = {astro-ph.GA}
}

@article{Matthee:2023utn,
    author = "Matthee, Jorryt and others",
    title = "{Little Red Dots: An Abundant Population of Faint Active Galactic Nuclei at z {\ensuremath{\sim}} 5 Revealed by the EIGER and FRESCO JWST Surveys}",
    eprint = "2306.05448",
    archivePrefix = "arXiv",
    primaryClass = "astro-ph.GA",
    doi = "10.3847/1538-4357/ad2345",
    journal = "Astrophys. J.",
    volume = "963",
    number = "2",
    pages = "129",
    year = "2024"
}

@article{Greene:2024phl,
    author = "Greene, Jenny E. and others",
    title = "{UNCOVER Spectroscopy Confirms the Surprising Ubiquity of Active Galactic Nuclei in Red Sources at z {\ensuremath{>}} 5}",
    doi = "10.3847/1538-4357/ad1e5f",
    journal = "Astrophys. J.",
    volume = "964",
    number = "1",
    pages = "39",
    year = "2024"
}

@article{Kocevski:2025tft,
    author = "Kocevski, Dale D. and others",
    title = "{The Rise of Faint, Red Active Galactic Nuclei at z {\ensuremath{>}} 4: A Sample of Little Red Dots in the JWST Extragalactic Legacy Fields}",
    eprint = "2404.03576",
    archivePrefix = "arXiv",
    primaryClass = "astro-ph.GA",
    doi = "10.3847/1538-4357/adbc7d",
    journal = "Astrophys. J.",
    volume = "986",
    number = "2",
    pages = "126",
    year = "2025"
}

@article{LIGOScientific:2026wfs,
    author = "Abac, A. G. and others",
    collaboration = "LIGO Scientific, VIRGO, KAGRA",
    title = "{GWTC-5.0: Observations from the Second Part of the Fourth LIGO-Virgo-KAGRA Observing Run and Updates to the Gravitational-Wave Transient Catalog}",
    eprint = "2605.27225",
    archivePrefix = "arXiv",
    primaryClass = "gr-qc",
    reportNumber = "LIGO-P2600152",
    month = "5",
    year = "2026"
}

@article{Heinrich:2021ufa,
    author = "Heinrich, Chen and Hu, Wayne",
    title = "{Reionization effective likelihood from Planck 2018 data}",
    eprint = "2104.13998",
    archivePrefix = "arXiv",
    primaryClass = "astro-ph.CO",
    doi = "10.1103/PhysRevD.104.063505",
    journal = "Phys. Rev. D",
    volume = "104",
    number = "6",
    pages = "063505",
    year = "2021"
}

@article{Kumar:2026vev,
    author = "Kumar, Soubhik and Toryk, Gabriella",
    title = "{Inflationary Origins of Not-Quite-Primordial Black Holes}",
    eprint = "2611.41581",
    archivePrefix = "arXiv",
    primaryClass = "astro-ph.CO",
    month = "11",
    year = "2026"
}

\end{document}